\documentclass[10pt,twocolumn]{article}
\usepackage[margin=2cm]{geometry}
\usepackage[T1]{fontenc}
\usepackage{lmodern}
\usepackage{amsmath,amssymb}
\usepackage{booktabs,tabularx}
\usepackage{xcolor}
\usepackage{listings}
\usepackage{url}
\usepackage[hidelinks]{hyperref}
\usepackage{cite}
\newcommand{\hlsfml}{\texttt{hls4ml}}
\newcommand{\tool}{\texttt{hls4ml-trainable}}

\title{\tool{}: generating on-chip training hardware\\from Keras models with \hlsfml{}}
\author{Manuel Blanco Valentin, Ryan Forelli, Houxuan Guo, Ethan Gindlesperger, Seda Ogrenci\\
\small Department of Electrical and Computer Engineering, Northwestern University, Evanston, IL, USA}
\date{\small December 2026}

\begin{document}
\maketitle

\begin{abstract}
\hlsfml{} translates trained neural networks into high-level-synthesis ready C++, but the hardware it produces can only run inference. We present \tool{}, an extension of \hlsfml{} that, from the same Keras model and configuration, also generates the backward pass, the loss gradient and the optimizer update, so that the generated design trains in the fixed-point arithmetic of the hardware. The extension is additive: it adds new files and changes four of \hlsfml{}'s own, and a project written with training disabled is file-for-file identical to stock \hlsfml{}. It covers dense, convolutional (also transposed), depthwise and separable, pooling, normalization, merge, attention, embedding and recurrent layers, sixteen activations, eleven losses and six optimizers, in both of \hlsfml{}'s I/O modes. Quantized layers from QKeras and HGQ2 train as their libraries train them. Each kernel, and whole networks in seven integration groups, have been verified by training the generated C++ in C simulation and comparing the resulting weights with Keras trained on the same samples; 1,946 automated tests pass. High-level synthesis of three designs gives the resources and clock of the training step against inference. 

\end{abstract}

\section{Introduction}
FPGAs run neural networks with latencies of nanoseconds to microseconds in particle-physics triggers, control systems and scientific instruments, and \hlsfml{}~\cite{hls4ml_acm_2026_paper,hls4ml2021,hls4ml2025platform} has made this accessible by generating the hardware description from a trained Keras or PyTorch model. Once deployed, however, such a network cannot change: when the detector, components of the facility or the sensor drift, the model needs to be retrained offline and the design is rebuilt. A recent position paper calls for FPGAs that learn in place, for quantum control, plasma control, adaptive optics, accelerator tuning and self-tuning instruments~\cite{hoang2026ultrafast}, and on-device learning is an active topic for microcontrollers~\cite{lin2022ondevice256kb,pavan2026odlsurvey}. Training hardware on FPGAs has so far been custom designed by hand for a specific network~\cite{mostafa2017hardware,murugan2014design,zhang2023efficient,ding2026localtrain} or generated with a single fixed-point format for all quantities~\cite{venkataramanaiah2019compiler}.

\tool{} adds training to the \hlsfml{} flow itself. The user keeps the Keras model and the \hlsfml{} configuration and adds a handful of keys; the generated project contains a \texttt{train\_step} top function that runs the forward pass, saves what the backward pass needs, computes the loss gradient, back-propagates through every layer and updates every trainable parameter, with every intermediate quantity in an explicit fixed-point type. This article describes the design (Section~\ref{sec:design}), what it covers (Section~\ref{sec:coverage}), how it is verified (Section~\ref{sec:verification}) and its current limitations (Section~\ref{sec:limits}).

\section{Design}
\label{sec:design}
\textbf{An extension, not a fork.} All code lives in new files: a Python package that configures, validates and writes the training design, C++ templates for the backward kernels, losses and optimizers, and the tests. Four files of \hlsfml{} are changed: the README, the packaging file, the citation file, and a one-line fix without which \texttt{SeparableConv2D} layers do not convert. With training disabled the writer produces exactly the stock project; a test asserts this for a CNN with batch normalization and for a dense network, in both I/O modes, by generating the project with stock \hlsfml{} and with \tool{} and comparing every file.

\textbf{Configuration.} Training is enabled in the \texttt{Model} section of the usual configuration, with keys named after Keras' own:
\begin{lstlisting}
Model:
  Trainable: True
  Optimizer: {name: Adam, learning_rate: 0.001}
  Losses: [categorical_crossentropy]
  BatchSize: 4          # power of two
  Precision: {default: fixed<16,6>,
              grad: ..., grad_accum: ...,
              opt_m: ..., opt_v: ...}
LayerName:
  conv1: {Trainable: False}   # frozen layer
\end{lstlisting}
Besides the stock precision variables (weights, biases, results, accumulators), four training types can be set per model or per layer: the gradient with respect to a layer's output, the batch accumulators of the weight and bias gradients, and the two optimizer moments. Unknown keys, unsupported Keras options and rules the hardware does not implement are explicit errors at configuration time, not silent defaults.

\textbf{The generated training step.} The writer walks the layer graph backwards from the loss. Every layer on the gradient path must have a backward kernel; otherwise generation stops with an error that names the layer (a layer can be frozen, or declared an identity or the end of the backward walk, explicitly). For each sample the step runs the forward kernels, keeping the activations the backward kernels need; computes the gradient of the configured loss with respect to the network output; calls the backward kernel of every layer in reverse order, which returns the gradient for the layer below and adds the parameter gradients to the batch accumulators; and, after \texttt{BatchSize} samples, applies the optimizer to every parameter group. Functions such as the exponential, logarithm and reciprocal square root are evaluated by tables or short series in fixed point. In trainable projects the inverse table of the softmax is addressed by the sum of the exponentials rounded to the nearest entry and it has as many entries as the sums need (16,384 for ten classes, 8,192 for five), so that the probabilities add up to one within $2.2\times10^{-5}$ on average, where the default tables of the \hlsfml{} version we build on gave an average sum of 1.076 (up to 1.244) for ten classes (\hlsfml{} has since rewritten its softmax, and in our tests its probabilities now add up to at most 1.03); projects that are not trained keep \hlsfml{}'s tables.

\textbf{I/O modes.} Both of \hlsfml{}'s I/O modes are supported. In \texttt{io\_stream} the training kernels currently buffer whole tensors and call the same arithmetic as \texttt{io\_parallel}; the two modes give bit-identical weights. This is a functional streaming interface, not yet a line-buffered dataflow implementation.

\textbf{Test bench and simulation.} The writer also emits a test bench that streams a data set through \texttt{train\_step} for a given number of epochs, writes the weights after training, and evaluates a held-out set. The project builds with the host C++ compiler for fast C simulation, or with the vendor's simulator. For large networks, the arrays of one training step above a size threshold are declared static to stay within the stack of a host process.

\section{Coverage}
\label{sec:coverage}
Table~\ref{tab:coverage} lists what can be trained. Each entry has a backward kernel in both I/O modes (the Bidirectional wrapper in \texttt{io\_parallel} only) and its own test against Keras.

\begin{table}[t]
\centering\footnotesize
\caption{What \tool{} trains (both I/O modes).}
\label{tab:coverage}
\begin{tabularx}{\columnwidth}{@{}lX@{}}
\toprule
Area & Supported \\
\midrule
Dense & Dense; per-token Dense on sequences \\
Convolution & Conv1D, Conv2D (strides, same/valid padding, 1$\times$1), depthwise 1D/2D, separable 1D/2D, transposed 1D/2D, zero padding, cropping 1D/2D \\
Pooling, shape & max and average pooling 1D/2D, global average 1D/2D, global max 1D/2D, upsampling 1D/2D, reshape, flatten, permute \\
Structure & merges (Add, Subtract, Multiply, Average, Maximum, Minimum, Concatenate, Dot), BatchNormalization, LayerNormalization \\
Sequences & MultiHeadAttention, EinsumDense, Embedding, SimpleRNN, GRU, LSTM, Bidirectional \\
Activations & ReLU, ReLU6, tanh, sigmoid, softmax, LeakyReLU, SELU, ELU, PReLU (trained slopes), ThresholdedReLU, softplus, softsign, hard sigmoid, linear, GELU, swish \\
Losses & MSE, MAE, MAPE, MSLE, categorical, sparse categorical, binary and focal cross-entropy, KL divergence, cosine similarity \\
Optimizers & SGD, SGD with momentum, Adam, RMSProp, AdaDelta, Adagrad \\
Quantized & QKeras \texttt{quantized\_bits} (also scaled), binary, ternary, \texttt{quantized\_relu}; HGQ2 QDense, QConv1D, QConv2D \\
Back ends & Vivado, Vitis (C simulation) \\
\bottomrule
\end{tabularx}
\end{table}

Layers without a backward kernel are refused with a message before any file is written. A few cases are refused because \hlsfml{} itself has no kernel or conversion for them: the Bidirectional wrapper in \texttt{io\_stream} (its backward direction needs the whole sequence, and \hlsfml{} has no streaming forward for it), padded 1D pooling in \texttt{io\_stream}, and Keras' \texttt{hard\_tanh} activation. Hard sigmoid is trained as \hlsfml{} computes it, with slope 0.2 where Keras~3 uses 1/6. On a tie, Maximum and Minimum pass the whole gradient to the first input, as TensorFlow does. Dropout with a non-zero rate, recurrent layers in the resource-saving implementation, and ReLU6 in \texttt{io\_stream} (which needs a forward kernel that \hlsfml{} does not yet have; a patch exists) are also refused.

\section{Verification}
\label{sec:verification}
\textbf{Oracle.} Each test trains the generated C++ for one or more steps and trains the same Keras model on the samples in the order the test bench used them. For every weight tensor we compute the largest absolute difference between the two, divided by the largest update Keras made to that tensor; a test passes when this ratio is below a tier: $10^{-4}$ for exact arithmetic at the wide format \texttt{ap\_fixed<48,16>} (the default of the training types), $2\times10^{-2}$ at narrower formats, and $5\times10^{-2}$ where a function is evaluated by a table. Dividing by the update, rather than by the weight, makes the test sensitive to the learning step itself.

\textbf{Kernels and networks.} Every backward kernel, loss and optimizer has its own test, and seven integration groups (115 tests) train whole networks end to end against Keras: a dense network with MSE and cross-entropy under SGD and Adam with a held-out pass; the six optimizers in both I/O modes; a CNN; a residual network; a depthwise-separable (MobileNet-style) network; attention, GRU and LSTM sequence models; and a network that combines the remaining layers with every loss. The suite has 1,946 tests, all passing in the released version: 1,935 in one environment and 11 in a second one that HGQ2 needs. Independent runs on separate copies of the repository reproduce the result. For quantized layers, one training step is compared with the library's own (QKeras with qkeras-v3 1.2.3, HGQ2 0.2.0).

\textbf{Vendor simulator.} For three networks, the test bench produces byte-identical output when compiled with Vitis HLS 2024.1's C simulation and with the host compiler.

\textbf{Larger networks.} Two transformers of 17,475 and 67,715 parameters (two blocks each) and a small CNN of 4,899 parameters, trained for two batches of four samples, agree with Keras within $4\times10^{-5}$ of the largest update in every weight tensor, in both I/O modes (largest ratios: $3.9\times10^{-5}$, $1.4\times10^{-5}$ and $1.5\times10^{-5}$). A transformer of 531,459 parameters (four blocks of 128 tokens), trained for one epoch of eight samples on an earlier commit, compiles in 479\,s and runs at about 77\,s per sample in host C simulation; its largest weight error is $9\times10^{-4}$ of the update. These runs measure agreement and cost, not learning.

\section{Synthesis}
\label{sec:synthesis}
We ran Vitis HLS 2024.1 C synthesis (nothing past it) for an AMD xczu7ev at a 5\,ns target on three small designs, a jet-tagging MLP (16-64-32-32-5), an MNIST MLP (784-128-10) and a small CNN, at 16 bits and with 8-bit weights (\hlsfml{}'s default truncating, wrapping fixed-point types), for the training step and for the inference-only project of the same network. 
With one multiplier per multiplication (reuse factor 1), the CNN's training step fits (25\% of the LUTs, 18\% of the DSPs); the jet MLPs does not (255\% of the DSPs). When each multiplier is shared by several multiplications, with the reuse factor of every layer chosen so that the design needs at most half of the part's 1{,}728 DSPs, the jet MLP's training step takes 77\% of the LUTs and 55\% of the DSPs. After the clock fix described at the end of this section, both training steps run at an estimated 3.63\,ns, the clock of the inference-only projects (so a design that trains does not slow down its inference: both run on the one clock); before it they reached only 5.9\,ns (CNN) and 7.8\,ns (jet MLP).
One training sample takes about 3,700 cycles (jet-tagging MLP) and 4,200 cycles (CNN) without the weight update, which adds about 8,400 cycles and 2,600 cycles, respectively, at the end of a batch; these are sums of the module latencies the tool reports, hence, upper bounds. The MNIST MLP's 784$\times$128 layer did not finish unrolling in 90 minutes with the latency strategy. The resource strategy also trains Dense and Conv2D layers: the trainable weights sit in a two-port RAM that the forward pass, the input gradient and the update share, with results bit-identical to the latency strategy (18 tests). On the jet-tagging MLP at 16 bits and the same reuse factors, the training step needs 118{,}051 LUTs (51\% of the device) instead of 178{,}394 (77\%), for 308 BRAM18 (49\%) instead of 39 and 15{,}526 cycles instead of 12{,}087. The MNIST MLP, which did not finish the HLS execution under the latency strategy, synthesizes under the resource strategy with 25 to 26\% of the LUTs; with 8-bit weights it uses 66\% of the block RAM and with 16-bit weights 96\% (about 307{,}000 cycles per sample). All are at an estimated 3.63\,ns. On the larger xcvu9p FPGA the same resource-strategy steps use 10\% (jet-tagging MLP) and 5\% (MNIST MLP) of the LUTs, with at most 13\% of the block RAM, at an estimated 3.55 to 3.57\,ns. The MNIST and xcvu9p figures were measured on the development version of the kernels; on the designs we re-measured, the released kernels use the same or 2 to 5\% fewer LUTs. Conv2D also trains under the resource strategy: for the small CNN at a reuse factor of 1 it takes 36\% of the xczu7ev's LUTs against 26\% for the latency strategy, in 5{,}566 instead of 6{,}824 cycles, so it saves no logic there. The records and scripts are in the repository (\texttt{docs/trainable/synthesis/}). The estimated clock of the training step is set by the glue between layers, where a light layer (an activation, a pooling) and the next layer are scheduled in one clock cycle. Registering the output of every light layer, which becomes the default, brings both training steps to an estimated 3.63\,ns, the clock of the inference projects, for 0.7\% (jet MLP) and 3.5\% (CNN) more LUTs, a few more BRAM18 (30 to 39, 6 to 10), and the same DSPs and cycles. The scripts and every record are in the repository.

\section{Limitations}
\label{sec:limits}
\begin{itemize}
\item \textbf{Formats.} Exact agreement with Keras is shown at the 48-bit format. At the 8 to 16-bit formats a practical deployed design would use, fixed-point training behaves differently from floating point (updates can round to zero, saturate or drift), and keeping it trainable there is the subject of our ongoing research work.
\item \textbf{Hardware.} Verification is by C simulation. We report high-level synthesis estimates only (Section~\ref{sec:synthesis}); no implementation, timing closure, co-simulation or on-board result is claimed. The layers added last are verified in C simulation only and were not synthesized; transposed convolutions, EinsumDense and SimpleRNN train under the latency strategy only. The synthesis numbers are for wrapping result types; with saturating Dense result types the jet-tagging MLP's training step does not fit this part (268{,}000 of 230{,}400 LUTs). The backward kernels and the optimizer updates are not yet pipelined or unrolled: a training sample takes thousands of cycles where inference takes tens. The resource strategy trains Dense and Conv2D layers (not 1$\times$1, depthwise or 1D convolutions, nor Conv2D on the Vivado backend), computes the input gradient of a Dense layer one weight per cycle, and has neither monitors nor a parallel backward pass yet.
\item \textbf{Streaming.} The \texttt{io\_stream} interface is functional, not a native dataflow implementation.
\item \textbf{Quantized layers.} Layers from QKeras and HGQ~\cite{sun2024hgq} are trained as their libraries train them, with a full-precision copy of each weight that the layer's quantizer reads. Quantizers without a rule (power-of-two weights, stochastic quantizers, folded batch normalization, transposed convolutions, per-axis and other scale options) are refused by name; quantized activations other than \texttt{quantized\_relu} are converted as \hlsfml{} converts them, with a warning where training differs from the library.
\item \textbf{Front ends.} Only Keras 3 models are supported.
\end{itemize}

\section{Availability}
We are contributing the extension to \hlsfml{} and integration onto the original interface is still under discussion (\url{https://github.com/fastmachinelearning/hls4ml/discussions/1636}). The code is available at \url{https://github.com/Memik-Lab/hls4ml-trainable} under \hlsfml{}'s licence (Apache-2.0).

\bibliographystyle{unsrt}
\bibliography{refs}
\end{document}